\documentclass[aps,prl,twocolumn,superscriptaddress,floatfix,amssymb]{revtex4-1}
\usepackage{amsmath}
\usepackage{graphicx}
\usepackage{xcolor}
\begin{document}

\title{Mesoscale Generative Forecasting of Persistent Active Flocking}

\author{Archit Harish}
\affiliation{The Institute of Mathematical Sciences, Taramani, Chennai, India}
\affiliation{Department of Mathematics, Amrita School of Physical Sciences, Amrita Vishwa Vidyapeetham, Coimbatore}

\author{Agnevesh Jagdish}
\affiliation{Department of Mathematics, Amrita School of Physical Sciences, Amrita Vishwa Vidyapeetham, Coimbatore}

\author{Abhinav Venkatraman}
\affiliation{Department of Mathematics, Amrita School of Physical Sciences, Amrita Vishwa Vidyapeetham, Coimbatore}

\author{Sabuj Mandal}
\affiliation{Department of Physics of Complex Systems, S. N. Bose National Centre for Basic Sciences, Kolkata}

\author{Suman Dutta}
\email{Email for Correspondence: d$_$suman1@cb.amrita.edu}
\affiliation{Amrita School of Artificial Intelligence, Coimbatore, Amrita Vishwa Vidyapeetham, India}

\begin{abstract}
 Despite their spontaneous collective organization, active fluids exhibit complex mesoscale dynamics shaped by density fluctuations, turbulence, and topological defects, challenging their predictability. We examine flocking states obtained by computer simulations of persistently self-propelled particles and develop a history-conditioned diffusion model to forecast the spatio-temporal evolution of the coarse-grained spatial density and velocity fields. Our simulations reveal that local alignment and phase separation occur during intermittent cluster mobility, even while the largest cluster size remains steady. These dynamic rearrangements give rise to active turbulence with broad vorticity tails and topological defects, driven by the prevalence of extreme interfacial mobilities. We train a neural model on coarse-grained density-velocity fields of these states and show that spatio-temporal forecasts remain reasonable in their first moment, preserving the sharp structure of the phase-separated patterns. Using a phenomenological hydrodynamic theory, we further interpret some of our results.
\end{abstract}

\maketitle


{\it Introduction.--} Collective intelligence in living and synthetic systems emerges from local interactions and environmental feedback, giving rise to coordinated motion in active dynamical states that self-organize without centralized control ~\cite{marchetti2013hydrodynamics,bechinger2016active,schweitzer2003brownian,catesreview}. Prominent examples span bird flocks ~\cite{thiollay1998flocking,heppner1997three}, school of fishes~\cite{hemelrijk2005density,parrish2002self}, swarms of insects~\cite{buhl2006disorder,couzin2003self}, herd of animals~\cite{fischhoff2007social,sueur2008organization}, and coordinated drone assemblies~\cite{schranz2020swarm,chung2018survey}. Across these widely separated scales, decentralized feedback loops couple local density and velocity correlations, enabling clusters to assemble, steer coherently, and rapidly adapt to local perturbations~\cite{olfati2006flocking,bechinger2016active,marchetti2013hydrodynamics,Kumar2014}.

\begin{figure*}[t]
    \centering
    \includegraphics[width=\linewidth]{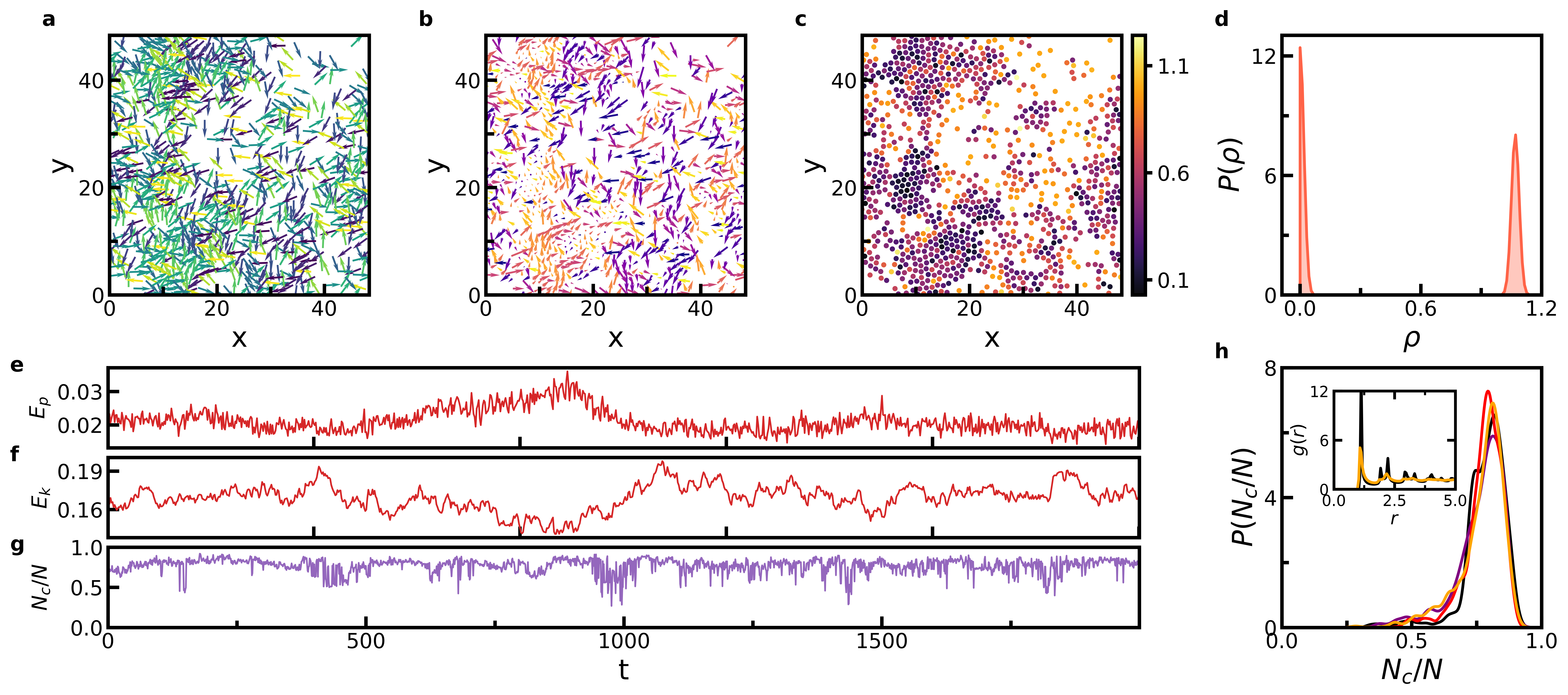}
    \caption{Persistent flocking in a system of $N = 1000$ active particles at $f = 1$. Typical spatial configurations shown for a flocking state with a large clustering: (a) active propulsion force orientations $f\mathbf{n}_i$, (b) particle velocity vectors $\mathbf{v}_i$ displaying emergent local alignment, and (c) the corresponding kinetic map color-coded by velocity magnitude $|\mathbf{v}|$. (d) Bimodal distribution of coarse-grained local density $P(\rho)$ at scale $\Delta \sim \sigma$, reflecting dense--dilute phase coexistence for $f=1$. Temporal evolution of (e) potential energy per particle $E_p$, (f) kinetic energy per particle $E_k$, and (g) normalized largest-cluster size $N_c/N$ for a representative steady-state trajectory at $f = 1$. The sampling interval for the steady-state trajectories shown in (e-g) has been $t=0.25 \tau_{LJ}$. The typical steady state trajectories was stored leaving out an initial window of $1.5\times10^3 \tau_{LJ}$, to ensure that the window is much larger than typical relaxation timescales. Particles within a distance of $r=1.4\sigma$ fall into the same cluster. (h) Steady-state probability distributions $P(N_c/N)$ across propulsion strengths $f = 0.5$ (black), $1$ (purple), $1.5$ (red), and $2$ (orange); inset: radial distribution function $g(r)$ showing short-range structural order within dense clusters, for $f=0.5$.}
    \label{fig:flocking}
\end{figure*}

Conventional first-principles models consider simplified propulsion and proximity rules for the emergent collective motion; they often struggle to yield tractable continuum descriptions that capture strong dynamical heterogeneities, non-Gaussian fluctuations, and defect-driven transport far from equilibrium~\cite{berthier2013non}. Although similar models have inspired developments of simplified descriptions for artificial swarms and autonomous assemblies~\cite{gazi2003stability,krieger2000ant}, reproducing explainability of multiscale organization is still largely lacking. On the other hand, deep generative models offer a compelling data-driven alternative for forecasting complex spatiotemporal fields, but often suffer from poor physical interpretability and rollout instability when separated from conservation laws~\cite{bechinger2016active,marchetti2013hydrodynamics}. A central open question is whether neural architectures grounded in physically meaningful coarse-grained observables can faithfully reverse-engineer the microscopic organization that hydrodynamics can interpret.

We investigate here the flocking states of persistent athermal active fluid at intermediate density. We consider a system of repulsive active particles with temporally persistent, randomly directed self-propulsion forces. We show that the system exhibits phase separation with flocking that persists for long intervals. Despite pronounced activity-dependent changes in local structure, the largest cluster size remains nearly unchanged, exhibiting only modest fluctuations. We show that simple interactions and persistent self-propulsion drive locally aligned flocking states, and how the resulting collective flows evolve into defect-mediated turbulence characterized by intermittent vorticity and dynamically heterogeneous events. We then show that a push-forward U-Net diffusion model, trained on coarse-grained density and velocity fields, reasonably forecasts mesoscale spatiotemporal dynamics within the first moment, while conserving global density and reproducing heterogeneous clustering statistics. Finally, we interpret phenomenologically using a mesoscale hydrodynamic description that connects the microscopic organization, turbulent flow and its neural surrogate dynamics.


{\it Model and Methods.--} We simulate an athermal liquid consisting of $N$ interacting active particles in two dimensions following periodic boundary conditions. Each particle $i$ has identical mass $m_i(=m)$ and position $\mathbf{r}_i(t)$ follows underdamped Langevin equation of motion, as given by
\begin{equation}
m_i \ddot{\mathbf{r}}_i = -\gamma \dot{\mathbf{r}}_i + \mathbf{F}_i^{\mathrm{WCA}} + f \mathbf{n}_i,
\label{eq:langevin}
\end{equation}
where $\gamma = m_i / \tau_{\mathrm{damp}}$ is the translational damping coefficient, $f$ is the magnitude of constant self-propulsion force, and $\mathbf{n}_i = (\cos\theta_i, \sin\theta_i)$ is the unit orientation vector of the acting \textit{persistent} self-propulsion force with the infinite persistence time. Pair interaction is governed by the purely repulsive Weeks--Chandler--Andersen (WCA) force $\mathbf{F}_i^{\mathrm{WCA}} = -\sum_{j \neq i} \nabla_i U_{\mathrm{WCA}}(r_{ij})$, with $U_{\mathrm{WCA}}(r) = 4\epsilon[(\sigma/r)^{12} - (\sigma/r)^6] + \epsilon$ for $r < r_c = 2^{1/6}\sigma$ and $0$ otherwise. We consider an extreme limit \cite{Dutta2025}, where thermal noise is completely absent and collective dynamics emerge exclusively from the competition between microscopic interactions and activity. We integrate the equations of motion for $\gamma=1$ using LAMMPS~\cite{Plimpton1995,Thompson2022} with a time-step $\delta t=0.005~\tau_{LJ}$ until the system reaches a non-equilibrium steady state. All measurements are done in LJ units, where $\epsilon$ and $\sigma$ are the energy scale and length-scale. We average statistical quantities over trajectories, and also over different steady-state configurations along a trajectory.

In the steady state, we further coarse-grain particle positions and velocities onto a uniform Eulerian grid partitioning
the domain $\Omega \subset \mathbb{R}^2$ into square cells $C_{j,k}$ of side $\Delta = \Delta x = \Delta y$. At each timestep $t$, letting $\mathcal{P}_{j,k}(t) = \{i \mid \mathbf{r}_i(t) \in C_{j,k}\}$ denote the particles occupying cell $C_{j,k}$, we define the local number density and coarse-grained velocity fields as
\begin{equation}
\rho_{j,k}(t) = \frac{|\mathcal{P}_{j,k}(t)|}{\Delta^2}, \qquad
\mathbf{V}_{j,k}(t) = \frac{1}{|\mathcal{P}_{j,k}(t)|}\sum_{i \in \mathcal{P}_{j,k}(t)} \mathbf{v}_i(t)
\label{eq:cg}
\end{equation}
for $|\mathcal{P}_{j,k}(t)| > 0$, and $\mathbf{V}_{j,k}(t) = \mathbf{0}$ otherwise.


{\it Emergent flocking and active turbulence--} We first analyze the particle level data obtained from our microscopic simulations to characterize the dynamics and structure which we show in Figs. 1-2. Figure~\ref{fig:flocking} shows the different dynamical behaviour that we observe in the non-equilibrium steady state obtained for $N = 1000$ particles with $f = 1$. Although the quenched propulsion axes $f\mathbf{n}_i$ remain orientationally disordered throughout the box [Fig.~\ref{fig:flocking}(a)], steric collisions spontaneously organize particle motion into coherent, locally aligned velocity domains [Fig.~\ref{fig:flocking}(b)]. This emergent velocity alignment---reminiscent of spontaneous symmetry breaking in polar active matter~\cite{Vicsek1995,TonerTu1998}---occurs without explicit alignment torques and remains strongly heterogeneous in speed. As shown in the kinetic map of Fig.~\ref{fig:flocking}(c), dense aggregates coexist with sparse, fast-moving gas regions, producing a distinctly bimodal local density distribution $P(\rho)$ [Fig.~\ref{fig:flocking}(d)]. Such dense--dilute coexistence and dynamic clustering are hallmarks of non-equilibrium flocking and motility-induced phase separation~\cite{Solon2015,Solon2015PRE,Mahault2019}, that continues to dynamically rearrange itself\cite{DUTTA2019256}, even without any external perturbation.

Temporal evolution of the system confirm that this phase-separated state continues to dynamically evolve rather than being statically arrested. Both the potential energy per particle $E_p$ [Fig.~\ref{fig:flocking}(e)] and kinetic energy per particle $E_k$ [Fig.~\ref{fig:flocking}(f)] fluctuate around a stationery value, while the normalized largest-cluster size $N_c/N$ undergoes intermittent dips signaling repeated breakup and coalescence of dense domains [Fig.~\ref{fig:flocking}(g)]. Howver, the steady-state distributions $P(N_c/N)$ remain peaked at large $N_c/N$ while shifting and broadening with propulsion force $f$ [Fig.~\ref{fig:flocking}(h)], and the radial distribution function $g(r)$ (inset) confirms presence of tightly packed local structure inside the clusters. Consistent with polar active fluids~\cite{Kyriakopoulos2019}, collective flow that we observe here under athermal conditions is inseparable from typical density and cluster fluctuations, typically observed in thermal systems \cite{bechinger2016active}.

\begin{figure}[t]
    \centering
    \includegraphics[width=1.05\linewidth]{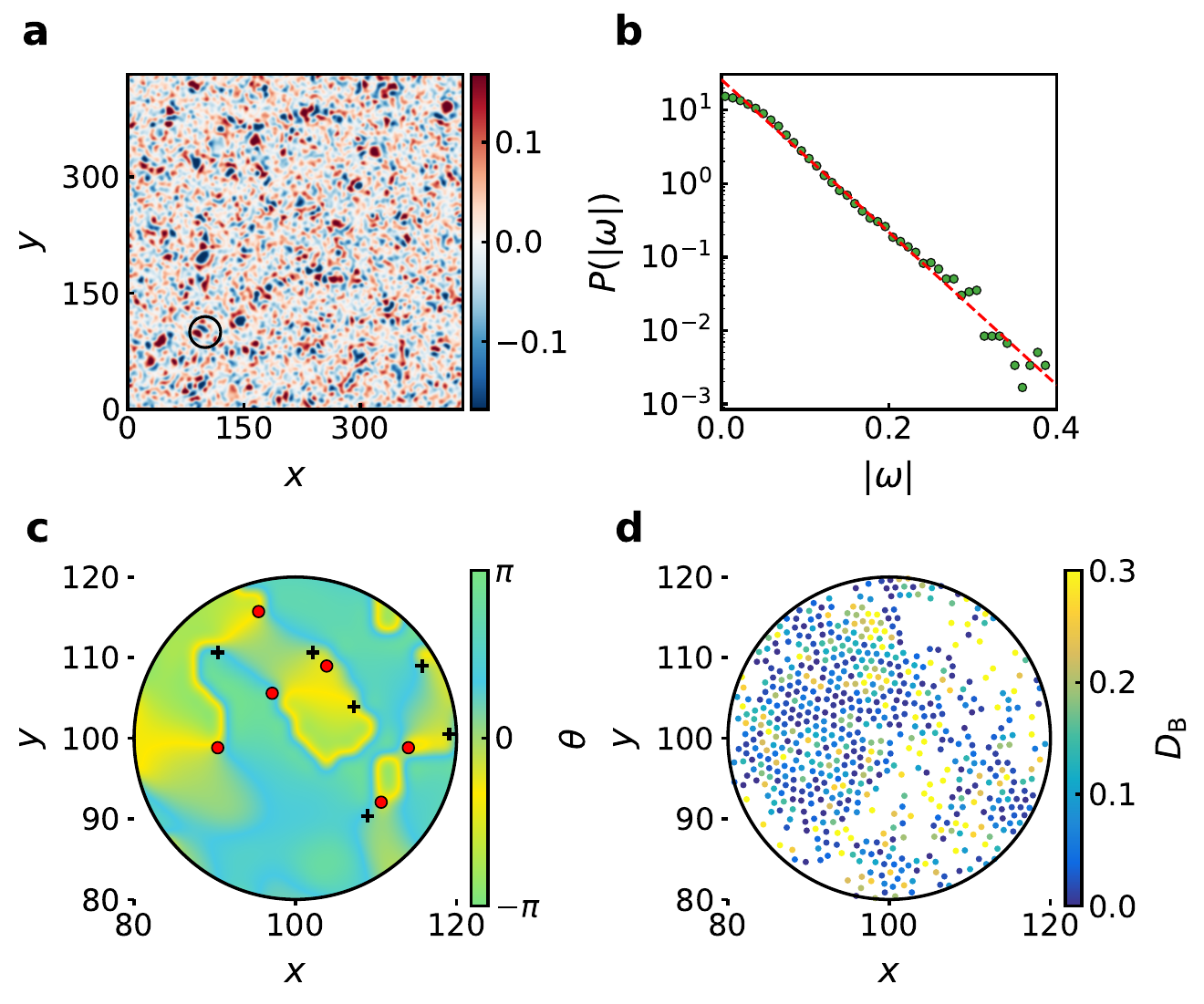}
    \caption{Active turbulence in large-scale persistent flocking ($N = 80\,000$, box length $L = 432.455\sigma$) for $f=1$. (a) Spatial map of the two-dimensional coarse-grained scalar vorticity field $\omega (= \nabla \times \mathbf{V})$, highlighting mesoscale vortex formation at a scale $256\times256$. (b) Probability distribution of vorticity magnitude $P(|\omega|)$ on a semi-logarithmic scale over $|\omega| \in [0, 0.4]$; the dashed red line shows an exponential fit $P(|\omega|) \sim \exp(-\alpha|\omega|)$, indicating vorticities are intermittently non-Gaussian. The raw vorticity field was processed with a Gaussian filter with periodic boundary conditions, with a standard deviation $\Sigma\sim 2.53\sigma$. (c) Magnified circular sub-domain of radius $R = 20\sigma$ centered at $(100\sigma, 100\sigma)$ [as marked in (a)], displaying the local velocity director orientation $\theta$ with isolated topological defects of winding charge $+1$ (red circles) and $-1$ (black crosses). (d) Extreme vulnerable particles within the region -$R$ are color-coded by the statistical Bhattacharyya distance $D_{\mathrm{B}} = (|\mathbf{v}_i| - \mu_v)^2 / (8\sigma_v^2)$, relative to the ensemble mean speed $\mu_v$ and variance $\sigma_v^2$. }
    \label{fig:turbulence}
\end{figure}

For a large systems with $N = 80\,000$ particles ($L = 432.455$) reveals fully developed active turbulence (Fig.~\ref{fig:turbulence}). The two-dimensional coarse-grained scalar vorticity field, $\omega (= \nabla \times \mathbf{V} \equiv \partial_x V_y - \partial_y V_x)$ forms intense, localized vortical patches embedded within a fluctuating flow background [Fig.~\ref{fig:turbulence}(a)]. Its magnitude distribution follows a clear exponential decay, $P(|\omega|) \propto \exp(-\alpha|\omega|)$ with $\alpha \approx 23.9$ [Fig.~\ref{fig:turbulence}(b)], demonstrating pronounced intermittent non-Gaussian behaviour characteristic of active turbulent flows~\cite{Thampi2014,Giomi2013}. Magnifying a typical circular sub-domain of radius $R = 20$ within the system reveals strong distortions in the local velocity director angle $\theta$ nucleated around isolated $+1$ and $-1$ topological defects [Fig.~\ref{fig:turbulence}(c)]\cite{vinaynatcom}. Remarkably, mapping the particle-level Bhattacharyya distance $D_{\mathrm{B}} = (|\mathbf{v}_i| - \mu_v)^2 / (8\sigma_v^2)$ within the marked region [Fig.~\ref{fig:turbulence}(d)]---which directly measures standardized squared excursions from the ensemble speed $\mu_v$ rather than local diffusivity~\cite{Bhattacharyya1943,Fukunaga1990}---uncovers spatially localized pockets of extreme particle speeds co-located with the defect cores and vortex shear zones. Rare non-Gaussian transport events are thus directly organized by the underlying topological flow structure, contributing to the active turbulence.

\begin{figure*}[t]
    \centering
    \includegraphics[width=0.95\linewidth]{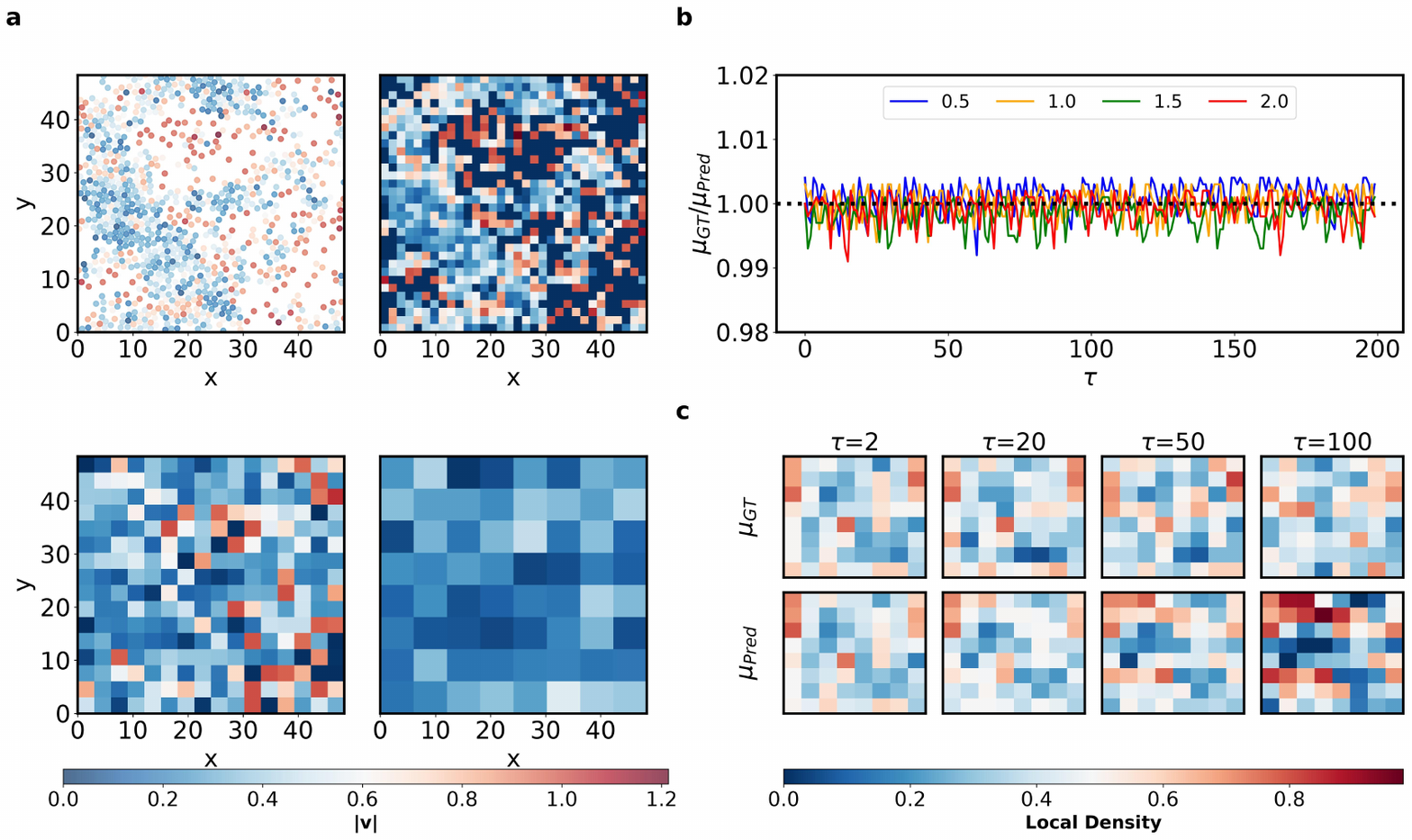}
    \caption{Mesoscale Autoregressive diffusion forecasting of flocking states: (a) Multi-scale coarse-graining of velocity magnitude, $|\mathbf{v}|$, from discrete particle coordinates for $N=1000$ (top-left) onto progressively coarser spatial grids, retaining coherent velocity correlations across active phase separation, at scales $32\times32$ (top-right), $16\times 16$ (bottom-left) and $8\times8$ (bottom-right), for a typical case for $f=1$. (b) Temporal evolution of the spatial mean density ratio $\mu_{\mathrm{GT}}/\mu_{\mathrm{Pred}}$ over the consecutive auto-regressive steps for different $f$, as marked, obtained at a scale $8\times8$ for $N=1000$; the dashed line at $\mu_{\mathrm{GT}}/\mu_{\mathrm{Pred}}=1.0$ denotes agreement within first moment. (c) Comparative snapshots of coarse-grained local density clustering between molecular dynamics ground truth ($\mu_{\mathrm{GT}}$, top row) and auto-regressive model forecasts ($\mu_{\mathrm{Pred}}$, bottom row) for different $\tau(=0.25\tau_{LJ})$, for $f=1$ at the same scale of (b). Here, the U-Net architecture comprises a single downsampling and upsampling stage with a bottleneck.  The encoder consists of a $3\times 3$ convolution mapping 33 channels ($3 \times 10$ (input channels $\times$ historical frames) followed by a $2 \times 2$ max pooling. The bottleneck comprises two $3\times3$ convolutional layers with 128 feature channels, while the decoder uses nearest-neighbour upsampling and a skip connection with the encoder features. GELU activations are used throughout, except at the final output layer, and circular padding is applied to all convolutions to enforce periodic boundary conditions. The resulting network contains 352899 trainable parameters. Temporal conditioning is provided through 10 consecutive historical frames, $(\mathcal{H}_t=(V_{t-9},\ldots,V_t))$, each comprising the two velocity components and density field on an $8\times8$ grid. These frames are concatenated along the channel dimension and combined with the three-channel perturbed current state, yielding a 33-channel network input. The model is initially trained for 100 epochs using the Adam optimizer, learning rate of 0.001 and batch size of 16. The noise scale $\beta$ is sampled independently from a uniform distribution over $\mathcal{U}[0.001, 0.05]$.}
    \label{fig:ml_forecast}
\end{figure*}


{\it Autoregressive denoising forecasting.--} We now validate whether such complex
dynamics can be ascribed to mesoscale dynamics directly extracted from the simulation
trajectories by coarse-graining. We encode the spatio-temporal data into a multi-channel
field tensor $V_t \in \mathbb{R}^{C \times H \times W}$ with $C = d + 1 = 3$ channels,
combining the normalized density $\rho_{i,j}(t)/N$ and both normalized velocity components
$(v_{x,i,j}(t)/v_0,\, v_{y,i,j}(t)/v_0)$ on an $H \times W$ spatial grid in $d = 2$
dimensions, where $H$ and $W$ denote the height and width of the discretized domain.
Given a conditioning window of $T_{\mathrm{in}}$ historical frames,
$\mathcal{H}_t = (V_{t-T_{\mathrm{in}}+1}, \ldots, V_t)$, we forecast future trajectories
$(V_{t+1}, \ldots, V_{t+T_{\mathrm{out}}})$ using a conditional denoising neural network
that learns the single-step transition from $\mathcal{H}_t$ to $V_{t+1}$. Multi-step
rollouts are auto-regressively generated for each predicted frame $\widehat{V}_{t+1}$ updates the
history to $\mathcal{H}_{t+1} = (V_{t-T_{\mathrm{in}}+2}, \ldots, V_t, \widehat{V}_{t+1})$
for the next predicted step.

We use a convolutional encoder--decoder architecture (U-Net) \cite{ronneberger2015u} based on  with circular
padding on all convolutional-layers to enforce the periodic boundary conditions of the
simulation domain. During training, a target state $V_{t+1}$ is perturbed by additive
Gaussian noise, $\widetilde{V}_{t+1} = V_{t+1} + \eta$, where
$\eta = \beta \epsilon$, $\epsilon \sim \mathcal{N}(0, I)$, and the noise scale is
sampled uniformly per sequence, $\beta \sim \mathcal{U}(\beta_{\min}, \beta_{\max})$.
Taking the channel-wise concatenation of the flattened history $\mathcal{H}_t$ and
$\widetilde{V}_{t+1}$ as input, the network $f_\theta(\widetilde{V}_{t+1}, \mathcal{H}_t)$
is trained to predict the injected perturbation $\eta$ by minimizing the mean-squared error
$\mathcal{L} = \mathbb{E}[\|\eta - f_\theta(\widetilde{V}_{t+1}, \mathcal{H}_t)\|_2^2]$,
yielding the reconstructed state
$\widehat{V}_{t+1} = \widetilde{V}_{t+1} - f_\theta(\widetilde{V}_{t+1}, \mathcal{H}_t)$.
During inference, each next frame is generated in a single denoising step initialized from
the most recent frame perturbed by Gaussian noise of scale $\beta_{\mathrm{infer}}$:
$\widetilde{V}_{t+1} = V_t + \beta_{\mathrm{infer}}\epsilon$, followed by
$\widehat{V}_{t+1} = \widetilde{V}_{t+1} - f_\theta(\widetilde{V}_{t+1}, \mathcal{H}_t)$.
For consistency, the predicted density channel is ensured to be
non-negative and rescaled to conserve the total mass of the final conditioning frame. To minimize error accumulation during auto-regressive rollouts, we further apply a two-step temporal push-forward training scheme: the differentiable prediction
$\widehat{V}_{t+1}$ from the first step is appended to the shifted conditioning window
$\mathcal{H}_{t+1}$ and used to predict $\widehat{V}_{t+2}$ in a follow-up step, optimizing
the joint loss $\mathcal{L} = \mathcal{L}_1 + \mathcal{L}_2$ so that compounding errors
are explicitly penalized.

Figure~\ref{fig:ml_forecast} evaluates our generative framework for spatio-temporal prediction across activity regimes. We investigate coarse-graining of $|\mathbf{v}|$ at multiple scales and is shown in  [Fig.~\ref{fig:ml_forecast}(a)], that we further use for the Neural framework. We observe that over $\tau (= 200)$ auto-regressive steps, the spatial mean density ratio between ground truth ($\mu_{\mathrm{GT}}$) and prediction $(\mu_{\mathrm{Pred}}$), $\mu_{\mathrm{GT}}/\mu_{\mathrm{Pred}}$, fluctuates around unity within $\sim \pm 1\%$ with no significant drift, even for different values of $f$ [Fig.~\ref{fig:ml_forecast}(b)], demonstrating emergent mass conservation without hard algebraic constraints. We further compare the spatio-temporal evolution of the coarse-grained density fields for the ground truth and the predicted frames [Fig.~\ref{fig:ml_forecast}(c)] show high spatial fidelity at short intervals, accurately tracking dense flocks and surrounding voids. At longer horizons, exact cell-by-cell alignment gradually decorrelates due to loss of memory and intermittent cluster rearrangements. However, the diffusion forecasts retain reasonable signatures of density segregation, realistic cluster length scales for the flocking states, suggesting robustness of the framework.


{\it Effective hydrodynamic theory.--} We attempt to connect observations from microscopic simulations, neural predictions and build understanding phenomenologically the effective hydrodynamics. For unit particle mass, the mesoscale hydrodynamics corresponding to Eq.~(\ref{eq:langevin}) can be written as: 
\begin{align}
\partial_t \rho + \nabla \cdot (\rho \mathbf{V}) &= 0, \qquad
\partial_t \mathbf{P} + \nabla \cdot \mathbf{J}_P = \mathbf{0}, \nonumber \\
\rho(\partial_t + \mathbf{V}\cdot\nabla)\mathbf{V} &= -\gamma\rho\mathbf{V} + \nabla \cdot \boldsymbol{\sigma} + f\mathbf{P},
\label{eq:hydro}
\end{align}
where $\boldsymbol{\sigma} = \boldsymbol{\sigma}^{\mathrm{kin}} + \boldsymbol{\sigma}^{\mathrm{int}}$ combines kinetic and Irving--Kirkwood steric stresses, and $\mathbf{P}$ is strictly conserved with polarization current $\mathbf{J}_P = \sum_i \mathbf{v}_i \mathbf{n}_i \delta(\mathbf{r}-\mathbf{r}_i)$ for $\dot{\theta}_i = 0$. Here, microscopic number density $\rho(\mathbf{r},t) = \sum_i \delta(\mathbf{r}-\mathbf{r}_i)$, momentum density $\rho\mathbf{V} = \sum_i \mathbf{v}_i\delta(\mathbf{r}-\mathbf{r}_i)$, active polarization density $\mathbf{P}(\mathbf{r},t) = \sum_i \mathbf{n}_i \delta(\mathbf{r}-\mathbf{r}_i)$ in the 2D plane $\mathbf{r} = (x,y)$, are used to combine these three balance laws.

Within the dense region, effective mobility decays and it also lowers the effective inverse compressibility toward mechanical instability, driving the spinodal clustering and bimodal $P(\rho)$ of Fig.~\ref{fig:flocking} while viscous--elastic momentum transfer aligns local velocities despite disordered $\mathbf{n}_i$. Dividing the momentum equation by $\rho$, it yields the compressible vorticity balance for $\omega = \nabla \times \mathbf{V}$:
\begin{align}
\partial_t \omega + \nabla \cdot (\omega \mathbf{V}) &= -\gamma \omega + \nabla \times \left(\rho^{-1}\nabla \cdot \boldsymbol{\sigma}\right) \nonumber \\
&\quad + \frac{f}{\rho}(\nabla \times \mathbf{P}) - \frac{f}{\rho^2}(\nabla \rho \times \mathbf{P}).
\label{eq:vorticity}
\end{align}
Equation~(\ref{eq:vorticity}) reveals that even in the total absence of microscopic torques, polarization-curl forcing ($f\rho^{-1}\nabla \times \mathbf{P}$) and active baroclinic torques ($-f\rho^{-2}\nabla\rho \times \mathbf{P}$)---whose sum equals $f\nabla \times (\mathbf{P}/\rho)$, the curl of the local mean propulsion orientation---together with steric stress-baroclinic couplings $\nabla \times (\rho^{-1}\nabla \cdot \boldsymbol{\sigma})$ persistently inject vorticity against substrate damping $-\gamma\omega$. This active curl forcing sustains mesoscale vortices, nucleates $\pm 1$ topological defects, and concentrates shear into exponential vorticity tails (our data suggests $P(|\omega|) \propto \exp(-\alpha|\omega|)$) that particles into a heterogeneous flow (the localized high-$D_{\mathrm{B}}$ particles as seen in Fig.~\ref{fig:turbulence}). Projecting Eqs.~(\ref{eq:hydro})--(\ref{eq:vorticity}) onto the observable state $V_t = (\rho, \mathbf{V})$ eliminates the hidden conserved field $\mathbf{P}$ and  microstructural stress $\boldsymbol{\sigma}$. It suggests that the reduced continuum dynamics is intrinsically non-Markovian and multiplicatively stochastic. This Mori--Zwanzig structure directly explains why closed-form deterministic PDEs break down far from equilibrium, whereas our conditional diffusion framework succeeds: the conditioning window $H_t$ encodes the memory of unresolved $(\mathbf{P}, \boldsymbol{\sigma})$ fields, reverse stochastic denoising samples defect-driven fluctuations without smearing interfaces, and push-forward training preserves the mass conservation implied by $\partial_t \rho + \nabla \cdot (\rho\mathbf{V}) = 0$ over intermediate-range intervals (Fig.~\ref{fig:ml_forecast}).


Our results connect flocking with defect-mediated emergent turbulence in active systems. Even in the quenched case of orientationally disordered propulsion, locally aligned velocity domains form spontaneously, in agreement with activity-driven velocity sorting and the growth of spatial correlations in dense active fluids ~\cite{Dutta2025}. Such phase coexistence and intermittent cluster rearrangements often couple microscopic heterogeneity and turbulent flows ~\cite{Klamser2025, Jiang2026}. Local vortices, topological defects, and exponential vorticity tails indicate strongly non-Gaussian fluctuations that produce intermittency and multiscaling in active turbulence ~\cite{Kiran2025}, as well as long-lived non-Gaussian dynamics from rare cooperative rearrangements in metastable liquids ~\cite{Vaibhav2026}. Because coarse-graining removes microscopic correlations but retains their imprint on collective transport, these fluctuations pose a major challenge for any closed mesoscale description. Recent observations of chirality-dependent sorting in motile active particles \cite{Kant2026} further highlight how microscopic motility and geometric constraints generate distinct nonequilibrium dynamical states, motivating their statistical characterization at mesoscopic scales. Motivated by recent advances in statistical and generative methods for interacting particles ~\cite{Pareek2026, Grenioux2026}, we tackle this with a history-conditioned diffusion model which forecasts the coupled density and velocity fields. Combined with effective hydrodynamics, we show that this provides a route to predict non-equilibrium collective dynamics directly from coarse-grained observables. The motility-induced destabilization of absorbing flocks \cite{Sharma2026} underscores the sensitivity of collective order to active driving, while our results address the complementary question of whether the resulting complex meso-scale dynamics remain statistically predictable.

{\it Conclusion.--}
We combine insights from computer simulations of persistent active liquids, compressible hydrodynamics, and autoregressive conditional diffusion forecasting. We show that persistent self-propulsion and microscopic interactions under athermal conditions are sufficient to give rise to local flocking, activity-induced phase coexistence, and defect-mediated turbulence with strongly non-Gaussian fluctuations. Across a range of activity strengths, while intermittent rearrangements progressively destroy microscopic order, the neural surrogate maintains a steady phase-separated morphology over intermediate time scales. Our minimal hydrodynamic description links collective dynamics, turbulence, and neural modelling. Importantly, mesoscale statistical predictability persists even after trajectory-level correspondence is lost, providing a framework for physics-informed generative modelling of active transport.






\bibliography{ref.bib}

\end{document}